\documentclass[twocolumn]{aastex631}
\usepackage{amsmath,amssymb,booktabs,multirow}
\usepackage{graphicx}
\usepackage{xcolor}
\usepackage{url}
\usepackage{placeins}
\definecolor{darkblue}{rgb}{0.0,0.0,0.55}
\hypersetup{colorlinks=true, citecolor=darkblue, linkcolor=darkblue, urlcolor=darkblue}
\newcommand{\astrom}{AstroMiNN}

\shorttitle{Label-efficient active learning for early transients}
\shortauthors{Kourtesis et al.}
\begin{document}

\title{Label-efficient active learning for early transient classification}

\author[0009-0007-2863-520X]{Dimitrios Kourtesis}
\affiliation{Department of Physics, Aristotle University of Thessaloniki, 54134 Thessaloniki, Greece}
\author[0000-0001-7357-0889]{Argyro Sasli}
\affiliation{School of Physics and Astronomy, University of Minnesota, Minneapolis, MN 55455, USA}

\author{Benny Border}
\affiliation{School of Physics and Astronomy, University of Minnesota, Minneapolis, MN 55455, USA}

\author[0000-0002-5490-5302]{Nikolaos Stergioulas}
\affiliation{Department of Physics, Aristotle University of Thessaloniki, 54134 Thessaloniki, Greece}

\author{Niharika Sravan}
\affiliation{Department of Physics, Drexel University, Philadelphia, PA 19104, USA}

\author[0009-0009-7000-8343]{Antoine Le Calloch}
\affiliation{School of Physics and Astronomy, University of Minnesota, Minneapolis, MN 55455, USA}

\author[0000-0003-1314-4241]{Sushant Sharma Chaudhary}
\affiliation{School of Physics and Astronomy, University of Minnesota, Minneapolis, MN 55455, USA}

\author[0009-0000-7512-9157]{Leo Conforti}
\affiliation{School of Physics and Astronomy, University of Minnesota, Minneapolis, Minnesota 55455, USA}

\author[0000-0001-7922-8494]{Sneha Maharjan}
\affiliation{School of Physics and Astronomy, University of Minnesota, Minneapolis, Minnesota 55455, USA}

\author[0000-0003-1227-3738]{Josiah Purdum}
\affiliation{Cahill Center for Astrophysics, California Institute of Technology, Pasadena, CA, 91125, USA}

\author[0000-0001-7648-4142]{Ben Rusholme}
\affiliation{IPAC, California Institute of Technology, 1200 E. California
             Blvd, Pasadena, CA 91125, USA}

\author[0000-0002-8532-9395]{Frank J. Masci}
\affiliation{IPAC, California Institute of Technology, 1200 E. California Blvd, Pasadena, CA 91125, USA}

\author[0000-0002-3168-0139]{Matthew J. Graham}
\affiliation{Cahill Center for Astrophysics, California Institute of Technology, Pasadena, CA, 91125, USA}

\author[0000-0002-5619-4938]{Mansi M. Kasliwal}
\affiliation{Division of Physics, Mathematics and Astronomy, California Institute of Technology, 1200 E California Blvd., Pasadena, CA 91125, USA}

\author[0000-0003-2242-0244]{Ashish A. Mahabal}
\affiliation{Division of Physics, Mathematics and Astronomy, California Institute of Technology, Pasadena, CA 91125, USA}
\affiliation{Center for Data Driven Discovery, California Institute of Technology, Pasadena, CA 91125, USA}

\author[0000-0002-8262-2924]{Michael W. Coughlin}
\affiliation{School of Physics and Astronomy, University of Minnesota, Minneapolis, MN 55455, USA}

\begin{abstract}
Early transient alerts rarely contain enough information for a secure classification, and only a fraction of them receive follow-up. We ask whether choosing which objects to label can train an early-alert classifier with fewer labels. We implement an active-learning loop around AstroMiNN, the image-and-metadata classifier of AppleCiDEr, and replay five-class classification on historical Zwicky Transient Facility alerts, using at most the first ten alerts per object and revealing the archived label only for queried objects. Several acquisition policies reach the validation macro-$F_1$ of the full-data model with about 30\% of the training labels, against about 70\% for random acquisition. From a fixed stratified start, Bayesian active learning by disagreement (BALD) reaches this target with 30--40\% of the labels in all 24 trajectories, and TAILOR in 16 of 24. The
checkpoints that reach it at 30\% match the full-data test
macro-$F_1$ but recover fewer tidal disruption events. BALD is therefore the first candidate for a prospective trial in an alert broker.
\end{abstract}

\keywords{Transient sources (1851) --- Time domain astronomy (2109) ---
Astronomy data analysis (1858) --- Astrostatistics (1882)}

\section{Introduction}\label{sec:intro}

The Zwicky Transient Facility \citep[ZTF;][]{bellm2019ztf,
graham2019ztf, dekany2020ztf, masci2019ztf} and the Vera C. Rubin
Observatory \citep{ivezic2019lsst} detect changes in the optical sky at
a rate that spectroscopic follow-up cannot match. The decision to
follow up a source often has to be made from its first few alerts,
before a well-sampled light curve or a spectrum is available. Alert
brokers support these decisions by filtering detections, adding
context and providing classification scores \citep{patterson2019ztf,
mahabal2019ml, moller2021fink, jegoudulaz2026boom}, and the follow-up
itself can be automated, from the selection of bright transients for
spectroscopy \citep{rehemtulla2024btsbot} to value-driven and
autonomous follow-up strategies for LSST and ZTF transients
\citep{sravan2020refitt, sravan2022autonomous, sravan2024machine}. A
follow-up observation
establishes the nature of an individual source, and the resulting
label can also help a classifier interpret subsequent alerts; the
objects most useful for the second purpose need not be those with the
highest probability of belonging to a class of immediate scientific
interest.

Pool-based active learning makes the choice of training labels
explicit \citep{settles2009survey}: a classifier scores a pool of
eligible unlabeled objects, an acquisition policy selects a batch for
labeling, and the returned labels are used to update the classifier.
In time-domain astronomy, active learning was proposed early on for
building ZTF training samples \citep{mahabal2019ml}, and it has been
used to correct the
selection bias of training sets for variable stars
\citep{richards2012active}, to choose spectroscopic targets for
photometric supernova classification in simulated and LSST-like data
\citep{ishida2019optimizing, kennamer2020resspect}, and, within the
Fink broker, to build training samples for early Type~Ia supernova
classification from ZTF alerts \citep{leoni2022fink, moller2025fink}.
Active anomaly detection follows the same loop with the aim of
discovery \citep{lochner2021astronomaly, ishida2021active,
pruzhinskaya2023supernova}. Here, we ask how much the choice of objects
matters when the goal is to improve an early-alert classifier across
several classes. This objective differs from finding as many examples
as possible of a particular rare class or from identifying objects
outside the taxonomy of the classifier, as studied with the
photometric FLARE module of AppleCiDEr \citep{sasli2026flare,
sasli2026anomaly}.

We introduce RELAY (Ranking and Evidence-based Label Acquisition for
time-domain surveys), a toolkit that connects object scoring, batch
selection, label feedback and model updating. We evaluate it with
AstroMiNN, the image-and-metadata classifier of AppleCiDEr
\citep{junell2026applecider}, in a retrospective replay of five-class
ZTF classification that uses at most the first ten alerts per object.
We compare acquisition policies with random selection at the same
labeling budget and ask how early their models reach the performance
of independently trained models that use all available training
labels.

We evaluated fifteen acquisition policies: random, entropy and margin
sampling \citep{settles2009survey}, entropy with diversity, balanced
exploration, core-set \citep{sener2018coreset}, BADGE
\citep{ash2020badge}, Fisher-batch \citep{ash2021bait}, BALD
\citep{mackay1992information, houlsby2011bald, gal2017bayesian}, the
adaptive TAILOR \citep{zhang2023tailor} and its uniform mixture, three
SIMILAR variants \citep{kothawade2021similar} and DIRECT
\citep{nuggehalli2023direct}. The main text follows six selective
policies and the random baseline across the label budget, and uses
SIMILAR-rare to illustrate how acquisition changes which classes are
represented in the training set; Appendix~\ref{app:learning-curves}
shows all fifteen. BALD and TAILOR reach the mean full-data validation
score by the second acquisition, with about 30\% of the training
objects labeled. We then test whether this early attainment is
repeatable over runs from a fixed stratified starting set and whether
the checkpoints that reach it perform equally well on held-out objects.
The paper is organized as follows. Section~\ref{sec:methods} describes
the loop, the data and the policies, Section~\ref{sec:results} presents
the replay, Section~\ref{sec:discussion} discusses the rare classes and
the design of a prospective broker trial, and
Section~\ref{sec:conclusions} summarizes our conclusions.

\section{Data and Methods}\label{sec:methods}

\subsection{The acquisition and label-feedback loop}

\begin{figure*}[!t]
  \centering
  \includegraphics[width=0.96\textwidth]{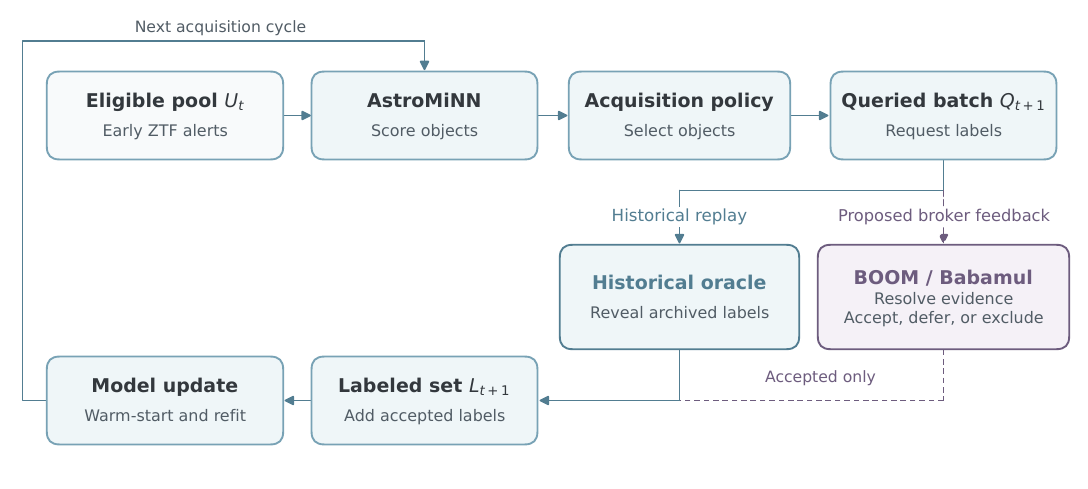}
  \caption{Object-level acquisition and label feedback. The solid blue path
  shows the historical replay evaluated in this work. Queried objects receive
  their archived labels and enter the cumulative training set. The dashed
  path shows the proposed broker workflow, in which evidence may be pending
  or outside the classification taxonomy. Only accepted labels contribute
  to the model update.}
  \label{fig:replay_workflow}
\end{figure*}

Figure~\ref{fig:replay_workflow} shows how the classifier, the
acquisition policy and the label source interact. After training on
the labeled set $L_t$, AstroMiNN scores the objects in the eligible
unlabeled pool $U_t$. An acquisition policy uses these outputs, and any
additional information it requires, to select a set of objects
$Q_{t+1}\subseteq U_t$. Once the labels are returned, the classifier is
updated on the cumulative labeled set and scores the remaining
candidates, so that the model used for acquisition changes from one
cycle to the next.

RELAY separates scoring, batch selection and pool updates from the
astronomy-specific rules for candidate eligibility and label
resolution. In this study, the candidates come from a fixed historical
ZTF sample, and an automated oracle reveals the archived class of each
queried object with no missing labels or observational delay. Every
queried object therefore moves from $U_t$ to $L_{t+1}$, and
$U_{t+1}=U_t\setminus Q_{t+1}$. Policies can use labels once they are
revealed and have no access to the archived labels of unqueried
objects.

In a prospective broker workflow, eligibility would be reassessed as
new alerts arrive, and a query would request or retrieve evidence
instead of returning a label immediately. The broker-facing design uses
the evidence available through BOOM and Babamul
\citep{jegoudulaz2026boom}: a resolver distinguishes accepted, pending
and out-of-scope outcomes, and only accepted labels enter the training
set. The experiments below use the historical oracle and therefore do
not measure the success rate, cost or latency of obtaining a label on a
live stream.

\subsection{Historical sample and training protocol}

We use the image-and-metadata branch of AppleCiDEr
\citep{junell2026applecider} in the AstroMiNN configuration with a
vision transformer (ViT) image tower. The input consists of the
science, reference and difference cutouts and the associated alert
metadata.  The labels are the spectroscopic classifications of the ZTF Bright Transient Survey \citep{fremling2020bts, perley2020bts}, obtained largely with the Spectral Energy Distribution Machine \citep[SEDM;][]{Blagorodnova2018, Rigault2019, Kim2022}
on the Palomar 60-inch telescope, and of the Fritz instance of SkyPortal
\citep{vanderwalt2019skyportal, coughlin2023fritz}, as compiled for AppleCiDEr \citep{junell2026applecider}. We retain at most the first ten alerts per object and classify objects into five groups: active galactic
nuclei (AGN), cataclysmic variables (CVs), Type~I supernovae (SN~I),
Type~II supernovae (SN~II) and tidal disruption events (TDEs). The
fixed training, validation and test splits contain 4,729, 2,365 and
2,365 distinct objects, respectively. The object is the unit of
acquisition and evaluation: acquiring one object makes all its retained
alerts available for training, and for evaluation we use the prediction
from its latest retained alert, so that objects with more detections
do not receive greater weight in the metrics.

For the main policy comparison, we initialize $L_0$ by sampling about
10\% of the training objects in each class, with a minimum of five per
class. This gives 476 labeled objects, including five of the 26
training TDEs, and the remaining 4,253 training objects form $U_0$.
Each acquisition cycle adds 473 objects, i.e. about 10\% of the
original training split, and the ninth cycle adds the final 469. After
the second acquisition, $L_2$ contains 1,422 objects, or 30.1\% of the
training split. The robustness study of Section~\ref{sec:robustness}
holds the stratified starting set fixed and varies the initial model
checkpoint and the trajectory seed.

All policies share the same model-update protocol. At each cycle, we
warm-start the image tower from the validation-selected weights of the
preceding cycle, reset the optimizer and the learning-rate scheduler,
and train on the entire cumulative labeled set. All layers of the image
ViT are trainable, while the pretrained non-image experts remain
frozen. We chose this recipe and the batch size in preliminary
experiments and held them fixed for the policy comparison. The
validation split is used for checkpoint selection within each cycle,
and the test split is used neither to select checkpoints nor to choose
acquisitions or tune the training.

\subsection{Acquisition policies}\label{sec:acquisition-policies}

The learning-curve comparison of Section~\ref{sec:results} evaluates
six selective policies against uniform random acquisition, which draws
objects from the eligible pool without replacement. We also describe
SIMILAR-rare, which we report only as a contrast in class coverage.

\paragraph{Entropy with diversity and balanced exploration.}
Predictive entropy measures the uncertainty of the current class
probabilities. For a batch of size $k$, entropy with diversity first
shortlists the $3k$ highest-entropy candidates, or the entire pool if
fewer are available. It starts from the most uncertain object and
repeatedly adds the candidate farthest from its nearest already
selected neighbor, in the space of unit-normalized inputs to the final
classifier layer; diversity is thus measured only within the new batch,
without reference to the existing labeled set. Balanced exploration draws
about 20\% of the batch uniformly at random and fills the rest by
reweighted entropy, giving a larger bonus to candidates with a higher
predicted probability for the classes with fewer confirmed labels. It
uses all predicted class probabilities and imposes no quotas based on
unobserved labels.

\paragraph{Fisher-batch.}
Our selector, inspired by BAIT \citep{ash2021bait}, computes the
expected Fisher information of the final linear layer from the features
and the predicted class probabilities, and projects the
class-conditioned gradients into a fixed 32-dimensional space. Starting
from the information in the labeled set, it greedily chooses the object
that most reduces
\begin{equation}
  \operatorname{tr}\!\left[
    \bar{F}_{U_t}\left(I+F_{L_t}+F_S\right)^{-1}
  \right],
  \label{eq:fisher_batch}
\end{equation}
where $\bar{F}_{U_t}$ is the mean projected Fisher matrix of the
unlabeled pool, $F_{L_t}$ and $F_S$ sum the projected information over
the labeled set and the current batch $S$, and $I$ is the identity,
which acts as a unit ridge. The gain is recomputed as the batch grows.
This is a forward-only approximation, without the backward swaps of
BAIT or full-network gradients.

\paragraph{BALD.}
Bayesian active learning by disagreement
\citep{houlsby2011bald, gal2017bayesian} scores an object with
stochastic class-probability vectors $p^{(s)}$ by
\begin{equation}
  a_{\mathrm{BALD}} =
  H\!\left(\frac{1}{S}\sum_{s=1}^{S} p^{(s)}\right)
  - \frac{1}{S}\sum_{s=1}^{S} H\!\left(p^{(s)}\right),
  \label{eq:bald}
\end{equation}
where $H$ is the categorical entropy, i.e. the entropy of the mean
prediction minus the mean entropy of the stochastic predictions. We use
$S=20$ Monte Carlo dropout passes, with the dropout mask held fixed
across objects within each pass, rank objects individually and take the
top-scoring candidates, without a joint batch objective.

\paragraph{TAILOR and the uniform mixture.}
The TAILOR controller adapts the Thompson-sampling approach of
\citet{zhang2023tailor} to three acquisition arms: Fisher-batch,
entropy with diversity and balanced exploration. For each batch
position, it samples a class distribution from the Dirichlet posterior
of each arm and chooses the arm whose sample has the largest expected
reward, with class rewards inversely proportional to the confirmed
counts (floored at one). The posteriors are updated after each batch
from the revealed classes, discounting previous counts, so that the
update uses class labels and no change in validation performance. The
uniform mixture draws the arms with equal probability at each position
and does not adapt. Both mixtures select distinct objects, and
neither is equivalent to drawing objects uniformly from the pool.

\paragraph{SIMILAR-rare.}
This variant of SIMILAR \citep{kothawade2021similar} uses a
facility-location mutual-information objective to favor objects whose
last-layer gradient embeddings resemble those of known rare-class
examples. The query set consists of the confirmed training objects of
the two rarest classes at initialization, CVs and TDEs, and is updated
as labels are revealed; no candidate labels are available to the
selector. We use this policy only to compare class coverage at the
early budget.

\subsection{Comparators, metrics and acquisition overlap}

The main replay compares policies across three seeds (135, 246 and
357). For each seed, all policies start from the same cycle-0
checkpoint and are compared with random acquisition at the same cycle
and label budget. A separate reference consists of AstroMiNN models
trained independently on all 4,729 training labels without sequential
acquisition. These full-data models provide a reference level of
performance, which is neither a ceiling nor an estimate of the final
acquisition cycle. When comparing policies over several cycles, we
first average the paired differences within each seed and then across
seeds, and we report the dispersion across seeds as the sample standard
deviation.

Our primary metric is the object-level macro-$F_1$, the unweighted mean
of the five class $F_1$ scores, each of which is the harmonic mean of
the precision and recall of the class. We also examine the balanced
accuracy (the unweighted mean of the class recalls), the class
precision, recall and $F_1$, and the false-positive counts.

To separate differences in acquisition from the overlap imposed by a
finite pool, we compute the Jaccard overlap $|A_t\cap B_t|/|A_t\cup
B_t|$ between the sets of objects acquired by two policies through
cycle $t$, excluding $L_0$, and compare it with the expectation for two
independent uniform subsets of the same size and with the minimum
feasible overlap. If both policies have acquired $m_t$ objects from a
common pool of $N$ objects, their intersection contains at least
$k_t=\max(0,2m_t-N)$ objects, and the Jaccard overlap is at least
$k_t/(2m_t-k_t)$. For the class coverage, we divide the number of
objects of each class in the cumulative labeled set, including $L_0$,
by the number of training objects of that class.

\section{Results}\label{sec:results}

\subsection{Policy performance and label efficiency}\label{sec:performance}

\subsubsection{Early performance relative to the full-data reference}

\begin{figure*}[!t]
  \centering
  \includegraphics[width=\textwidth]{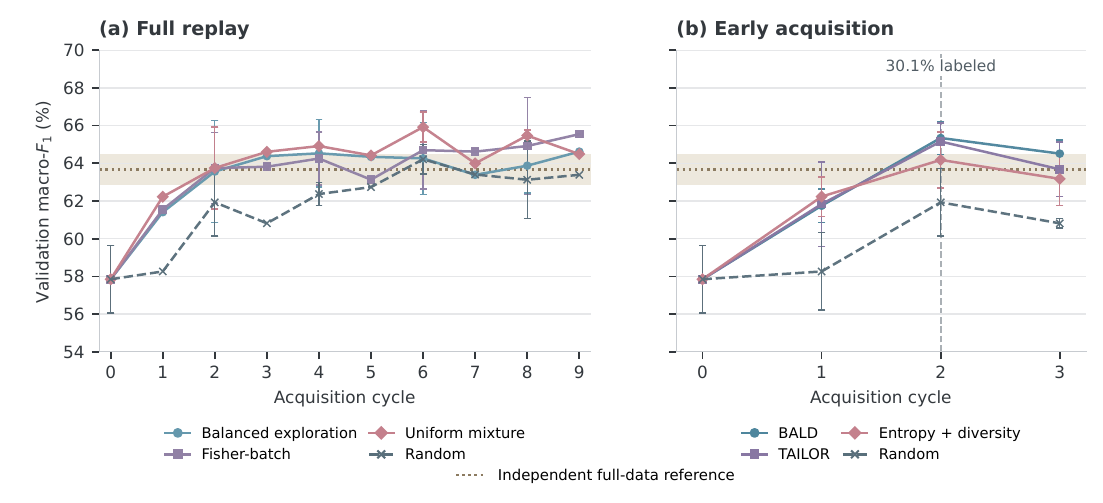}
  \caption{Validation macro-$F_1$ in the stratified-start replay.
  (a) Full learning curves for balanced exploration, Fisher-batch and
  the uniform mixture. (b) Early cycles for BALD, TAILOR and entropy with
  diversity. Random acquisition appears in both panels. Points are
  three-seed means, with sample standard deviations shown every other
  cycle in (a) and at every cycle in (b). The dotted line and band mark
  the mean and one sample standard deviation of the independent
  full-data models.}
  \label{fig:policy_curves}
\end{figure*}

Figure~\ref{fig:policy_curves} shows how quickly the acquisition
policies approach the performance of the full-data models. Panel (a)
follows three policies over the full replay: Fisher-batch, balanced
exploration and the uniform mixture. Fisher-batch and the uniform
mixture first exceed the full-data mean of $63.67\%$ at cycle 2, while
balanced exploration is within $0.10$ percentage points at that cycle
and crosses the reference at cycle 3. Their learning curves fluctuate
thereafter, but each stays above the reference in most of the remaining
cycles, and all three outperform random acquisition on average in each
window of Table~\ref{tab:policy_vs_random}.

Panel (b) shows a different early pattern. BALD, TAILOR and entropy
with diversity exceed the reference at cycle 2 and give back part of
the gain at cycle 3. BALD and TAILOR show the largest cycle-2 gains,
with mean validation macro-$F_1$ of $65.34\%$ and $65.16\%$,
respectively, against $61.93\%$ for random acquisition at the same
budget, which makes them the natural candidates for the repeatability
test of Section~\ref{sec:robustness}.

The clearest difference from random acquisition is the label budget at
the first crossing. Five of the six selective policies exceed the
reference at cycle 2, when $30.1\%$ of the training objects are
labeled, and balanced exploration reaches it one cycle later, while the
mean random curve crosses only at cycle 6, at about $70\%$. These are
crossings of the mean validation curves; individual runs vary, as
Section~\ref{sec:robustness} quantifies.

\subsubsection{Same-budget gains and finite-pool overlap}

The advantage over random acquisition persists late in the replay but
becomes smaller. For all six selective policies, the mean paired gain
is positive in all three windows and smallest in cycles 5--9
(Table~\ref{tab:policy_vs_random}). The decrease is not monotonic in
every case: the uniform mixture and balanced exploration gain more in
cycles 3--4 than in cycles 1--2.

\begin{table}[t]
  \centering
  \caption{Validation macro-$F_1$ advantage over random acquisition at
  the same budget, in percentage points. Differences are averaged over
  cycles within each seed before computing the mean and sample
  standard deviation across the three seeds.}
  \label{tab:policy_vs_random}
  \footnotesize
  \setlength{\tabcolsep}{2.5pt}
  \begin{tabular}{@{}lrrr@{}}
    \toprule
    Policy & Cycles 1--2 & Cycles 3--4 & Cycles 5--9 \\
    \midrule
    Fisher-batch         & $2.55\pm1.20$ & $2.44\pm0.62$ & $1.21\pm1.26$ \\
    Balanced exploration & $2.39\pm2.41$ & $2.86\pm1.06$ & $0.72\pm1.26$ \\
    Uniform mixture      & $2.89\pm3.12$ & $3.17\pm1.28$ & $1.48\pm0.44$ \\
    BALD                 & $3.45\pm1.07$ & $2.07\pm0.72$ & $0.94\pm0.86$ \\
    TAILOR               & $3.40\pm2.42$ & $2.11\pm1.46$ & $1.34\pm1.53$ \\
    Entropy + diversity  & $3.11\pm0.97$ & $0.85\pm0.59$ & $0.73\pm0.48$ \\
    \bottomrule
  \end{tabular}
\end{table}

The fixed pool makes late scores less informative about the choice of
labels. By cycle 2, each policy had queried 946 of the 4,253 eligible
objects, so that two policies could still have selected disjoint sets.
The measured cumulative Jaccard overlaps at that cycle ranged from 35\%
to 52\% across the six policies, averaged over matched seeds and
excluding the pair TAILOR and uniform mixture, which share their
acquisition arms; BALD and TAILOR overlapped by 42\% while reaching
similar validation scores. By cycle 8, even the most dissimilar
cumulative sets had to overlap by about 78\%, and at exhaustion all
policies had acquired the same objects, although the final checkpoints
can still differ because the objects entered training in a different
order. The early cycles therefore give the clearest comparison of label
efficiency, although this constraint alone does not explain the
decreasing gain over random acquisition.

\subsubsection{Performance changes after reaching the reference}

After each run first reached its seed-matched full-data validation
score, later batches still changed the classifiers, but the gains in
macro-$F_1$ were smaller and less consistent. TDEs and CVs together
accounted for about 58\% of the absolute class-level movement in these
later transitions. To obtain this fraction, we divided the change in
$F_1$ of each class at each step by five, took its absolute value so
that gains and losses could not cancel, summed these contributions over
the six policies and took the share due to TDEs and CVs. The scores of
these two classes are sensitive to a few true or false positives
because their validation samples are small, especially for TDEs. The
confusion between SN~I and SN~II also persists in the full-data
models: from the false-negative and false-positive totals of each
class, the smallest number of SN~I--SN~II misclassifications
compatible with those totals accounts for at least 68\% of all
validation errors across the three fits. Additional labels can thus
help individual classes without the broad gains in macro-$F_1$ seen at
the start of the replay.

\subsection{Repeatability of early gains under a stratified start}\label{sec:robustness}

A mean curve does not show how often an individual run reaches the
reference. We therefore repeated BALD and TAILOR from the same
stratified set of 476 labeled objects, with the training recipe and
batch size fixed. We used the three cycle-0 checkpoints trained on
that set (seeds 135, 246 and 357) and, for each of them, seven
additional trajectory seeds (1001--1007) per policy, which gives 24
trajectories per policy including the three original runs. The extra
trajectories vary the randomness in acquisition and training while the
starting set stays fixed, and trajectories that share an initial
checkpoint are not independent repetitions of the initialization.

\begin{figure*}[!t]
  \centering
  \includegraphics[width=\textwidth]{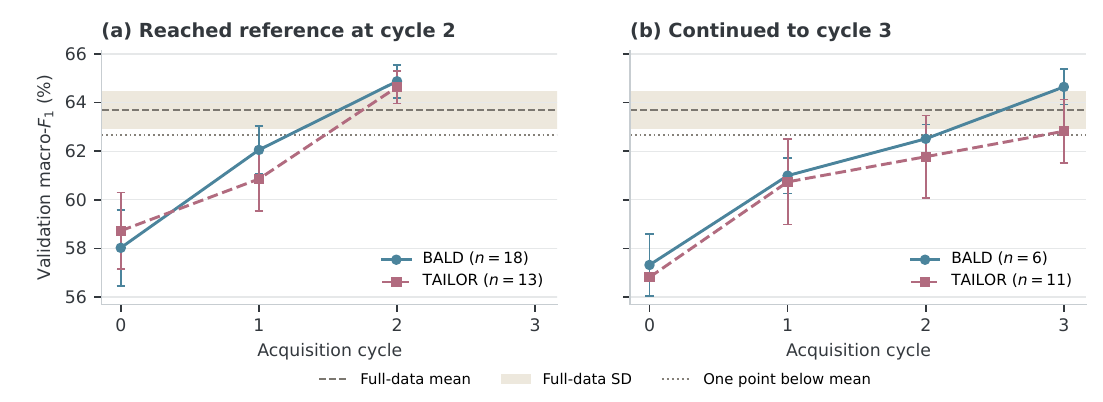}
  \caption{Validation macro-$F_1$ for BALD and TAILOR with a fixed
  stratified starting set. (a) Trajectories that reached the full-data
  mean at cycle 2. (b) The remaining trajectories, continued to cycle 3.
  Points are equally weighted cohort means, with error bars of one
  sample standard deviation; the cohorts are defined by the cycle-2
  validation result and share initial checkpoints. The dashed line and
  shaded band show the mean and one sample standard deviation of the
  three full-data fits, and the dotted line lies one percentage point
  below that mean.}
  \label{fig:robustness_curves}
\end{figure*}

A trajectory reaches the reference if its validation macro-$F_1$ meets
or exceeds the mean of the three full-data fits (63.67\%); this common
target differs from the seed-matched comparison of
Section~\ref{sec:performance}. We continued the runs that fell short at
cycle 2 for one more acquisition, from 1,422 to 1,895 labeled objects
(30.1\% and 40.1\% of the training set), and
Figure~\ref{fig:robustness_curves} shows the two outcome groups
separately.

At cycle 2, BALD reached the reference in 18 of 24 runs (75.0\%) and
TAILOR in 13 of 24 (54.2\%). All six BALD runs that fell short reached
the target after one more batch, with a mean gain of 2.13 percentage
points. The 11 continued TAILOR runs gained 1.05 points on average, and
three of them crossed the reference at cycle 3, while six ended within
one point of the reference or above it. In total, all 24 BALD
trajectories reached the reference at cycle 2 or 3, against 16 of 24
for TAILOR (66.7\%). These totals count attainment at either budget;
we did not continue the successful runs, so they do not show whether
the early successes would have stayed above the reference.

\subsection{Early acquisition and class-level performance}\label{sec:early}

\subsubsection{Class coverage at the early budget}

\begin{figure}[t]
  \centering
  \includegraphics[width=\columnwidth]{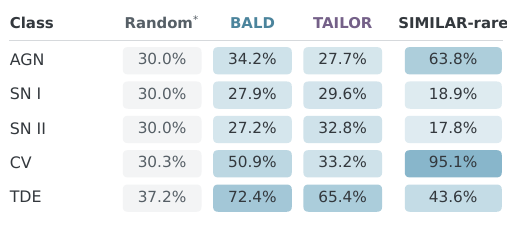}
  \caption{Fraction of each training class labeled through cycle 2,
  including $L_0$. Each policy uses 1,422 labels. Random ($^{*}$) is
  the expected coverage from the same stratified start at that budget.
  BALD and TAILOR show the cycle-2 means, and SIMILAR-rare the original
  three-seed replay.}
  \label{fig:cycle2_acquisitions}
\end{figure}

BALD and TAILOR reach similar aggregate scores with different labeled
sets. Figure~\ref{fig:cycle2_acquisitions} shows the fraction of each
training class labeled by cycle 2, counting both the 476 labels of
$L_0$ and the 946 acquired ones. BALD covered more of the CVs and AGN,
TAILOR covered more SN~II, and both included a large fraction of the
26 training TDEs, 18.8 for BALD and 17.0 for TAILOR on average. These
counts describe what the policies labeled and do not identify which
class drove their gains.

At the same budget, random acquisition would label 30.1\% of the
training set. The expectation for each class in
Figure~\ref{fig:cycle2_acquisitions} is its fixed $L_0$ count plus the
expected number drawn from the remaining pool ($946/4{,}253$ of the
remaining objects of that class), divided by its training count. This
gives a higher baseline for TDEs (37.2\%), since five of the 26
training TDEs were already in $L_0$, and BALD and TAILOR still labeled
a much larger share of the TDEs than this expectation.

SIMILAR-rare provides a contrast: by cycle 2 it had labeled about 95\%
of the CVs but only 44\% of the TDEs. A similarity-based selector may
be more effective when the learned representation separates its target
classes clearly; the acquisition counts alone cannot establish that a
poor separation caused the difference, but they motivate revisiting
rare-class selection if the representation improves during online
learning.

\subsubsection{Held-out performance of the cycle-2 successes}

\begin{figure*}[t]
  \centering
  \includegraphics[width=0.97\textwidth]{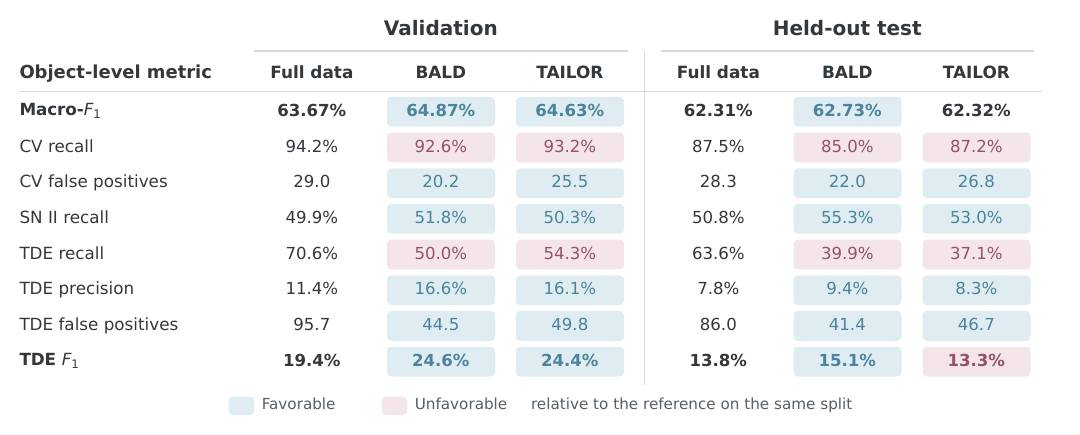}
  \caption{Validation and held-out test performance of the
  stratified-start checkpoints that reached the validation reference at
  cycle 2. BALD ($n=18$) and TAILOR ($n=13$) used 1,422 training labels
  each, and the reference is the mean of three fits on 4,729 labels.
  Entries are means over checkpoints, and false positives are counts of
  objects. Validation contains 92 CVs, 341 SN~II and 17 TDEs, and test
  contains 91 CVs, 347 SN~II and 11 TDEs. Shading shows the direction of
  the change with respect to the reference on the same split, without
  implying statistical significance.}
  \label{fig:cycle2_split_matrix}
\end{figure*}

We evaluated the fixed cycle-2 checkpoints that reached the validation
reference, 18 for BALD and 13 for TAILOR, which were identified without
any use of the test results. Figure~\ref{fig:cycle2_split_matrix}
compares their mean scores with the three full-data fits on each split.
With 30.1\% of the training objects labeled, these checkpoints reached
a test macro-$F_1$ of 62.73\% for BALD and 62.32\% for TAILOR, against
the full-data mean of 62.31\%. On both splits, the CV recall was
slightly lower and the SN~II recall higher, with fewer CV false
positives. This comparison covers the checkpoints that succeeded on
validation, and it neither estimates the test performance of all 24
trajectories per policy nor establishes statistical equivalence to the
reference.

The TDE recall is the clearest exception. It fell from 70.6\% for the
full-data validation reference to 50.0\% for BALD and 54.3\% for
TAILOR, and on test from 63.6\% to 39.9\% and 37.1\%, respectively.
Both policies made fewer TDE false-positive predictions, with a higher
precision, but neither recovered the same fraction of true events.
With 17 validation and 11 test TDEs, one additional correct
classification changes the recall of a single run by 5.9 and 9.1
percentage points, respectively. The early checkpoints therefore
retained near-reference aggregate performance with far fewer labels,
while leaving a substantial completeness gap for TDEs.

\section{Discussion}\label{sec:discussion}

In the ZTF replay, the choice of which objects to label made the
largest difference while the training set was still small. Since all
policies start from the same labeled set and are compared at the same
budget, the earlier crossing of the selective policies is a result
about label efficiency. This agrees with our earlier work on the
AppleCiDEr classifiers, where an active review loop on the FLARE
ranking recovered out-of-taxonomy transients with fewer inspections
than the blind ranking \citep{sasli2026flare}, and where the order in
which a new class is confirmed changed how fast it was learned: the
most anomalous members taught the classifier less than random members,
and selection by the classifier recovered part of the difference
\citep{sasli2026anomaly}. As the fixed pool shrank, the policies had
fewer ways to choose different objects and their gains over random
acquisition decreased. The later labels can still improve individual
classes, and a live stream brings objects that differ from those
already acquired.

The held-out comparison shows that the early checkpoints recover the
aggregate full-data performance and lose part of the TDE completeness.
The small number of TDEs limits how precisely we can estimate this gap,
but the lower recall appears on both splits. The proposed broker trial,
however, would start from \astrom{} trained on the full historical
training set, which had a higher TDE recall on both splits, and the
question online is whether new labels can improve on that starting
point.

Dedicated spectroscopic programs could provide more rare-class labels.
The Z+LIONS survey targets nuclear transients, including TDEs, in the
Rubin footprint and reports its classifications through the Transient
Name Server \citep[TNS;][]{ztf2026lions}, and searches of DESI spectra
have yielded new and confirmed CVs that could supplement the alert
labels where the sources can be matched \citep{inight2026desicv}. More
confirmed objects would provide both new training examples and a
better basis for measuring rare-class performance.

In the replay, every object already had a historical label, so that
every query could be resolved. A first broker trial could instead query
labels that become available through existing sources such as TNS and
Fritz \citep{coughlin2023fritz}, without commissioning new
observations. BALD and random acquisition would start from the same
full-data checkpoint and select the same number of objects from the
same eligible stream in each comparison window, with the same rules for
retrieving and accepting labels, and we would report how many
selections yielded usable labels and how long they took to arrive.
Comparing the two updated models would test whether the choice of
objects helped, and a frozen copy of the starting model would show
whether updating helped at all. BALD would be the first policy to test
given its repeatability in the replay, and TAILOR could be compared
with the uniform mixture of its arms to test the value of adaptation
when labels are delayed or missing. If the policies later direct new
observations, the comparison should be made at a matched observing
time, including the attempts that did not yield a classification, as
in the science-driven follow-up strategies of
\citet{sravan2022autonomous, sravan2024machine}.

The objects used for testing should not be chosen by either
acquisition policy, since training labels are selected to improve the
model and need not represent the stream
\citep{farquhar2021activebias, kossen2021activetesting}. The models
would share a separate validation set for checkpoint selection or score
calibration, and we would test them on a set of later alerts drawn
independently of the training selections, with no object shared across
training, validation and test. For each test object, we would save the
predictions of all models at the same early-alert stage and score them
after a fixed wait for labels \citep{gama2013stream}, so that every
model is compared on the same resolved objects. Since some objects are
more likely than others to receive a label, the resulting scores would
describe the resolved sample, and we would report the resolved fraction
and the number of confirmed objects per class alongside them. The
validation set would be refreshed if the stream changes, and, if a
prospective test informs further development, the revised approach
should be assessed on a fresh set of later objects
\citep{dwork2015reusable}.

The AstroMiNN replay exercises only part of RELAY. The package also
provides model-independent acquisition interfaces, configurable query
budgets, pool states for labeled, unlabeled and pending objects, tools
for collecting and resolving label evidence, and BOOM catalog and
evidence adapters \citep{jegoudulaz2026boom}. We have also run the loop
with the photometric classifier FLARE \citep{sasli2026flare}, and it can
use the scores of spectroscopic classifiers such as ASTRANet
\citep{sasli2026astranet} when their inputs are available at the
decision stage.
The next development step is to integrate RELAY into the BOOM workflow
for a prospective trial. Extending the trial to Rubin would require
revisiting the alert eligibility and testing the policies under a
different cadence and depth \citep{ivezic2019lsst}, and the policy
ranking found here may change with another model or survey.

When the broker selects several objects at once, the highest individual
BALD scores may identify candidates that carry similar information.
BatchBALD selects objects for their joint information about the model
parameters \citep{kirsch2019batchbald}, and we plan to assess it as a
broker-scale extension, for example on a shortlist of eligible
candidates, comparing it with pointwise BALD in both the learning gain
at a matched query budget and the time needed to select each batch.

\section{Conclusions}\label{sec:conclusions}

We used a historical replay of the ZTF alert stream to test whether choosing which objects to label could reduce the number of labels needed to train an early-alert classifier. Several acquisition policies matched the mean full-data validation macro-$F_1$ with about 30\% of the training objects, while random acquisition needed about 70\%. From a fixed stratified starting set, BALD reached this target by cycle 2 or 3 in all 24 trajectories, and TAILOR in 16 of 24. The cycle-2 checkpoints of both policies that reached the target attained a test macro-$F_1$ close to that of the full-data model, although both recovered a smaller fraction of the TDEs. These results agree with earlier studies on ZTF and simulated LSST data, in which uncertainty-based acquisition outperformed random selection
\citep{ishida2019optimizing, kennamer2020resspect, leoni2022fink,
moller2025fink}, and extend them to a multi-class taxonomy that
includes rare classes.

BALD is therefore the first candidate for a prospective trial in the BOOM broker \citep{jegoudulaz2026boom}, where the AppleCiDEr
classifiers already run, with TAILOR as a second policy for comparison. Starting from the full historical model, such a trial would test whether BALD improves early classification more than random selection at the same query budget, including when labels arrive late or not at all, and evaluating the updated and frozen models on the same independently selected later alerts would show whether the gains extend to new objects and to the rare classes. The same protocol can then be applied to the Rubin alert stream.

\section*{Code Availability}\label{sec:availability}

The RELAY code and experiment scripts are available at
\url{https://github.com/applecider-ml/relay}.

\section*{Acknowledgments}
The UMN authors acknowledge support from the National Science Foundation with grant numbers PHY-2117997, PHY-2308862 and PHY-2409481. A.S. and M.C. acknowledge support from LSST-DA through grants 2025-SFF-LFI-14-Coughlin, 2026-SFF-LFI-17-Sasli, and 2026-LSSTDA-SFF-Events-11-Sasli. LINCC Frameworks is supported by Schmidt Sciences, a philanthropic initiative founded by Eric and Wendy Schmidt, as part of the Virtual Institute of Astrophysics (VIA).

Based on observations obtained with the Samuel Oschin Telescope 48-inch and the 60-inch Telescope at the Palomar Observatory as part of the Zwicky Transient Facility project. ZTF is supported by the National Science Foundation under Grants No. AST-1440341, AST-2034437, and currently Award \#2407588. ZTF receives additional funding from the ZTF partnership. Current members include Caltech, USA; Caltech/IPAC, USA; University of Maryland, USA; University of California, Berkeley, USA; Cornell University, USA; Drexel University, USA; University of North Carolina at Chapel Hill, USA; Institute of Science and Technology, Austria; National Central University, Taiwan, German Center for Astrophysics, Germany, and OKC, University of Stockholm, Sweden. Operations are conducted by Caltech's Optical Observatory (COO), Caltech/IPAC, and the University of Washington at Seattle, USA.

\textbf{\textit{AI disclosure statement.}} During the preparation of this manuscript, the authors used AI tools to assist with editing portions of the text. The authors reviewed and revised the AI-assisted text and take full responsibility for the content of the manuscript.

\appendix

\section{Additional acquisition-policy comparisons}\label{app:learning-curves}

\begin{figure}[!ht]
  \centering
  \includegraphics[width=\textwidth]{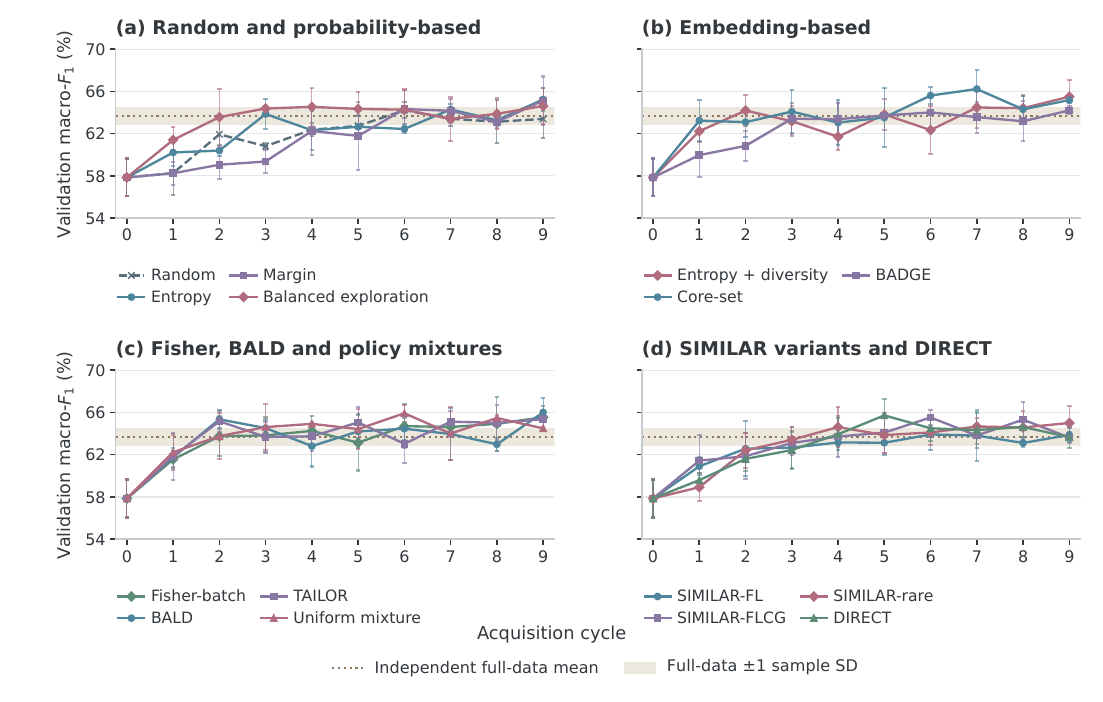}
  \caption{Object-level validation macro-$F_1$ for the 15 acquisition
  policies in the nine-cycle replay. All policies start from the same
  stratified set of 476 labeled objects. Points are means over the
  training seeds 135, 246 and 357, with error bars of one sample
  standard deviation. The dotted line and shaded band show the mean and
  one sample standard deviation of the full-data models.}
  \label{fig:optional_learning_curves}
\end{figure}

Figure~\ref{fig:optional_learning_curves} places the policies of
Section~\ref{sec:results} alongside the other selectors evaluated from the same stratified starting set. The entropy-based policies show how the learning curves change when the uncertainty ranking is combined with diversity or with class balancing and random exploration, and the uniform mixture is a non-adaptive comparison with the same arms as TAILOR. Differences between policies that change several choices at once cannot be attributed to any single component.

\clearpage

\FloatBarrier
\bibliographystyle{aasjournal}
\bibliography{references}

@techreport{settles2009survey,
  author = {Settles, Burr},
  title = {Active Learning Literature Survey},
  institution = {University of Wisconsin--Madison, Department of Computer Sciences},
  number = {1648},
  year = {2009},
  url = {https://minds.wisc.edu/items/37538f44-36ae-413e-8967-e6c831e17a8e}
}

@article{mackay1992information,
  author = {MacKay, David J. C.},
  title = {Information-Based Objective Functions for Active Data Selection},
  journal = {Neural Computation},
  volume = {4}, number = {4}, pages = {590--604}, year = {1992},
  doi = {10.1162/neco.1992.4.4.590}
}

@article{bellm2019ztf,
  author = {Bellm, Eric C. and others},
  title = {The Zwicky Transient Facility: System Overview, Performance, and First Results},
  journal = {Publications of the Astronomical Society of the Pacific},
  volume = {131}, pages = {018002}, year = {2019},
  doi = {10.1088/1538-3873/aaecbe}
}

@article{ivezic2019lsst,
  author = {Ivezi{\'c}, {\v Z}eljko and others},
  title = {{LSST}: From Science Drivers to Reference Design and Anticipated Data Products},
  journal = {The Astrophysical Journal},
  volume = {873}, pages = {111}, year = {2019},
  doi = {10.3847/1538-4357/ab042c}
}

@article{moller2021fink,
  author = {M{\"o}ller, Ana{\"i}s and Peloton, Julien and Ishida, Emille E. O. and others},
  title = {Fink, a new generation of broker for the {LSST} community},
  journal = {Monthly Notices of the Royal Astronomical Society},
  volume = {501}, number = {3}, pages = {3272--3288}, year = {2021},
  doi = {10.1093/mnras/staa3602}
}

@article{leoni2022fink,
  author = {Leoni, Marco and Ishida, Emille E. O. and Peloton, Julien and M{\"o}ller, Ana{\"i}s},
  title = {Fink: Early supernovae {Ia} classification using active learning},
  journal = {Astronomy \& Astrophysics},
  volume = {663}, pages = {A13}, year = {2022},
  doi = {10.1051/0004-6361/202142715}
}

@inproceedings{gal2017bayesian,
  author = {Gal, Yarin and Islam, Riashat and Ghahramani, Zoubin},
  title = {Deep Bayesian Active Learning with Image Data},
  booktitle = {Proceedings of the 34th International Conference on Machine Learning},
  series = {Proceedings of Machine Learning Research},
  volume = {70}, pages = {1183--1192}, year = {2017},
  url = {https://proceedings.mlr.press/v70/gal17a.html}
}

@inproceedings{sener2018coreset,
  author = {Sener, Ozan and Savarese, Silvio},
  title = {Active Learning for Convolutional Neural Networks: A Core-Set Approach},
  booktitle = {International Conference on Learning Representations}, year = {2018},
  url = {https://mlanthology.org/iclr/2018/sener2018iclr-active/}
}

@inproceedings{ash2020badge,
  author = {Ash, Jordan T. and Zhang, Chicheng and Krishnamurthy, Akshay and Langford, John and Agarwal, Alekh},
  title = {Deep Batch Active Learning by Diverse, Uncertain Gradient Lower Bounds},
  booktitle = {International Conference on Learning Representations}, year = {2020},
  url = {https://mlanthology.org/iclr/2020/ash2020iclr-deep/}
}

@inproceedings{ash2021bait,
  author = {Ash, Jordan T. and Goel, Surbhi and Krishnamurthy, Akshay and Kakade, Sham},
  title = {Gone Fishing: Neural Active Learning with Fisher Embeddings},
  booktitle = {Advances in Neural Information Processing Systems}, volume = {34}, year = {2021},
  url = {https://papers.nips.cc/paper_files/paper/2021/hash/4afe044911ed2c247005912512ace23b-Abstract.html}
}

@inproceedings{kirsch2019batchbald,
  author = {Kirsch, Andreas and van Amersfoort, Joost and Gal, Yarin},
  title = {{BatchBALD}: Efficient and Diverse Batch Acquisition for Deep Bayesian Active Learning},
  booktitle = {Advances in Neural Information Processing Systems}, volume = {32}, year = {2019},
  url = {https://papers.nips.cc/paper_files/paper/2019/hash/95323660ed2124450caaac2c46b5ed90-Abstract.html}
}

@article{dwork2015reusable,
  author = {Dwork, Cynthia and Feldman, Vitaly and Hardt, Moritz and Pitassi, Toniann and Reingold, Omer and Roth, Aaron},
  title = {The reusable holdout: Preserving validity in adaptive data analysis},
  journal = {Science}, volume = {349}, number = {6248}, pages = {636--638}, year = {2015},
  doi = {10.1126/science.aaa9375}
}

@article{junell2026applecider,
  author = {Junell, Alexandra and Sasli, Argyro and Fontinele Nunes, Felipe and others},
  title = {{AppleCiDEr}. I. Dataset, Methods, and Infrastructure},
  journal = {Publications of the Astronomical Society of the Pacific},
  year = {2026}, volume = {138}, pages = {054508},
  doi = {10.1088/1538-3873/ae55cb},
  eprint = {2507.16088}, archivePrefix = {arXiv}
}

@misc{sasli2026flare,
  author = {Sasli, Argyro and Fontinele Nunes, Felipe and Zhang, Xuanrui and Kourtesis, Dimitrios and others},
  title = {Photometric classification and out-of-taxonomy detection of {ZTF} transients with {FLARE}},
  year = {2026}, eprint = {2610.30656}, archivePrefix = {arXiv},
  primaryClass = {astro-ph.IM}, url = {https://arxiv.org/abs/2610.30656}
}

@misc{sasli2026astranet,
  author = {Sasli, Argyro and Xu, Maojie and Junell, Alexandra and Markoff, Hailey and others},
  title = {Catching Disguised Transients with {ASTRANet}: Anomaly-Aware Spectroscopic Classification and Conformal Calibration},
  year = {2026}, eprint = {2607.08044}, archivePrefix = {arXiv},
  primaryClass = {astro-ph.IM}, url = {https://arxiv.org/abs/2607.08044}
}

@misc{sasli2026anomaly,
  author = {Sasli, Argyro and Coughlin, Michael W.},
  title = {Anomaly-ranked confirmation slows new-class learning},
  year = {2026}, eprint = {2611.03250}, archivePrefix = {arXiv},
  url = {https://arxiv.org/abs/2611.03250}
}

@article{jegoudulaz2026boom,
  author = {Jegou du Laz, Theophile and Coughlin, Michael W. and Bachant, Peter and others},
  title = {{BOOM} and Babamul: A Real-time, Multi-survey, Optical Alert Broker System Operating at Scale},
  journal = {Publications of the Astronomical Society of the Pacific},
  year = {2026}, volume = {138}, pages = {064503},
  doi = {10.1088/1538-3873/ae6fef},
  eprint = {2511.00164}, archivePrefix = {arXiv}
}

@inproceedings{kothawade2021similar,
  author = {Kothawade, Suraj and Beck, Nathan and Killamsetty, Krishnateja and Iyer, Rishabh},
  title = {{SIMILAR}: Submodular Information Measures Based Active Learning In Realistic Scenarios},
  booktitle = {Advances in Neural Information Processing Systems},
  year = {2021}, volume = {34},
  url = {https://proceedings.neurips.cc/paper_files/paper/2021/hash/9af08cda54faea9adf40a201794183cf-Abstract.html}
}

@inproceedings{zhang2023tailor,
  author = {Zhang, Jifan and Shao, Shuai and Verma, Saurabh and Nowak, Robert},
  title = {Algorithm Selection for Deep Active Learning with Imbalanced Datasets},
  booktitle = {Advances in Neural Information Processing Systems},
  year = {2023}, volume = {36},
  doi = {10.52202/075280-0422}
}

@inproceedings{farquhar2021activebias,
  author = {Farquhar, Sebastian and Gal, Yarin and Rainforth, Tom},
  title = {On Statistical Bias in Active Learning: How and When to Fix It},
  booktitle = {International Conference on Learning Representations},
  year = {2021},
  url = {https://openreview.net/forum?id=JiYq3eqTKY}
}

@inproceedings{kossen2021activetesting,
  author = {Kossen, Jannik and Farquhar, Sebastian and Gal, Yarin and Rainforth, Tom},
  title = {Active Testing: Sample-Efficient Model Evaluation},
  booktitle = {Proceedings of the 38th International Conference on Machine Learning},
  series = {Proceedings of Machine Learning Research},
  volume = {139}, pages = {5753--5763}, year = {2021},
  url = {https://proceedings.mlr.press/v139/kossen21a.html}
}

@article{gama2013stream,
  author = {Gama, Jo{\~a}o and Sebasti{\~a}o, Raquel and Rodrigues, Pedro Pereira},
  title = {On evaluating stream learning algorithms},
  journal = {Machine Learning},
  volume = {90}, number = {3}, pages = {317--346}, year = {2013},
  doi = {10.1007/s10994-012-5320-9}
}

@misc{ztf2026lions,
  author = {{Zwicky Transient Facility}},
  title = {{Z+LIONS}: {ZTF} + {LSST} Inventory of Nuclear Transients and Supernovae},
  year = {2026},
  url = {https://www.ztf.caltech.edu/ztf-lions.html}
}

@article{inight2026desicv,
  author = {Inight, K. and G{\"a}nsicke, B. T. and Aungwerojwit, A. and others},
  title = {1000 cataclysmic variables identified from {DESI} spectroscopy},
  journal = {Monthly Notices of the Royal Astronomical Society},
  year = {2026}, pages = {stag2061}, doi = {10.1093/mnras/stag2061},
  eprint = {2607.22836}, archivePrefix = {arXiv}
}

@article{graham2019ztf,
  title={The Zwicky Transient Facility: Science Objectives},
  author={Graham, Matthew J. and others},
  journal={PASP}, volume={131}, number={1001}, pages={078001}, year={2019}
}

@article{dekany2020ztf,
  title={The Zwicky Transient Facility: Observing System},
  author={Dekany, Richard and Smith, Roger M. and Riddle, Reed and Feeney, Michael and Porter, Michael and Hale, David and Zolkower, Jeffry and Belicki, Justin and Kaye, Stephen and Henning, John and others},
  journal={Publications of the Astronomical Society of the Pacific},
  volume={132},
  number={1009},
  pages={038001},
  year={2020},
  doi={10.1088/1538-3873/ab4ca2},
  eprint={2008.04923},
  archivePrefix={arXiv}
}

@article{masci2019ztf,
  author  = {Masci, Frank J. and Laher, Russ R. and Rusholme, Ben and others},
  title   = {The Zwicky Transient Facility: Data Processing, Products, and
             Archive},
  journal = {Publications of the Astronomical Society of the Pacific},
  volume  = {131}, number = {995}, pages = {018003}, year = {2019},
  doi     = {10.1088/1538-3873/aae8ac}
}

@article{patterson2019ztf,
  title={The Zwicky Transient Facility Alert Distribution System},
  author={Patterson, Maria T. and Bellm, Eric C. and Rusholme, Ben and Masci, Frank J. and Juric, Mario and Krughoff, K. Simon and Golkhou, V. Zach and Graham, Matthew J. and Kulkarni, Shrinivas R. and Helou, George and others},
  journal={Publications of the Astronomical Society of the Pacific},
  volume={131},
  number={995},
  pages={018001},
  year={2019},
  doi={10.1088/1538-3873/aae904},
  eprint={1902.02227},
  archivePrefix={arXiv}
}

@article{fremling2020bts,
  author  = {Fremling, C. and Miller, A. A. and Sharma, Y. and others},
  title   = {The Zwicky Transient Facility Bright Transient Survey. I.
             Spectroscopic Classification and the Redshift Completeness of
             Local Galaxy Catalogs},
  journal = {The Astrophysical Journal},
  volume  = {895},
  number  = {1},
  pages   = {32},
  year    = {2020},
  doi     = {10.3847/1538-4357/ab8943}
}

@article{perley2020bts,
  author  = {Perley, D. A. and Fremling, C. and Sollerman, J. and others},
  title   = {The Zwicky Transient Facility Bright Transient Survey. II. A
             Public Statistical Sample for Exploring Supernova Demographics},
  journal = {The Astrophysical Journal},
  volume  = {904},
  number  = {1},
  pages   = {35},
  year    = {2020},
  doi     = {10.3847/1538-4357/abbd98}
}

@article{vanderwalt2019skyportal,
  author = {van der Walt, Stefan J. and Crellin-Quick, Arien and Bloom, Joshua S.},
  title = {{SkyPortal: An astronomical data platform}},
  journal = {Journal of Open Source Software},
  volume = {4},
  pages = {1247},
  year = {2019},
  doi = {10.21105/joss.01247}
}

@article{coughlin2023fritz,
  author = {Coughlin, Michael W. and Bloom, Joshua S. and Nir, Guy and others},
  title = {{A data science platform to enable time-domain astronomy}},
  journal = {The Astrophysical Journal Supplement Series},
  volume = {267},
  pages = {31},
  year = {2023},
  doi = {10.3847/1538-4365/acdee1}
}

@article{ishida2021active,
  author  = {Ishida, E. E. O. and Kornilov, M. V. and Malanchev, K. L. and others},
  title   = {Active Anomaly Detection for Time-domain Discoveries},
  journal = {Astronomy \& Astrophysics},
  volume  = {650}, pages = {A195}, year = {2021},
  doi     = {10.1051/0004-6361/202037709}
}

@article{lochner2021astronomaly,
  author  = {Lochner, Michelle and Bassett, Bruce A.},
  title   = {Astronomaly: Personalised Active Anomaly Detection in Astronomical
             Data},
  journal = {Astronomy and Computing},
  volume  = {36},
  pages   = {100481},
  year    = {2021},
  doi     = {10.1016/j.ascom.2021.100481}
}

@article{richards2012active,
  author  = {Richards, Joseph W. and Starr, Dan L. and Brink, Henrik and Miller, Adam A. and Bloom, Joshua S. and Butler, Nathaniel R. and James, J. Berian and Long, James P. and Rice, John},
  title   = {Active Learning to Overcome Sample Selection Bias: Application to Photometric Variable Star Classification},
  journal = {The Astrophysical Journal},
  volume  = {744},
  pages   = {192},
  year    = {2012},
  eprint  = {1106.2832}
}

@article{ishida2019optimizing,
  author  = {Ishida, E. E. O. and Beck, R. and Gonz{\'a}lez-Gait{\'a}n, S. and de Souza, R. S. and Krone-Martins, A. and others},
  title   = {Optimizing spectroscopic follow-up strategies for supernova photometric classification with active learning},
  journal = {Monthly Notices of the Royal Astronomical Society},
  volume  = {483},
  pages   = {2--18},
  year    = {2019},
  eprint  = {1804.03765}
}

@inproceedings{kennamer2020resspect,
  author    = {Kennamer, Noble and Ishida, Emille E. O. and Gonz{\'a}lez-Gait{\'a}n, Santiago and de Souza, Rafael S. and Ihler, Alexander and others},
  title     = {Active learning with {RESSPECT}: Resource allocation for extragalactic astronomical transients},
  booktitle = {2020 IEEE Symposium Series on Computational Intelligence (SSCI)},
  pages     = {3115--3124},
  year      = {2020},
  eprint    = {2010.05941}
}

@article{moller2025fink,
  author  = {M{\"o}ller, A. and others},
  title   = {Real-time active learning for optimised spectroscopic follow-up: Enhancing early {SN Ia} classification with the {Fink} broker},
  journal = {Publications of the Astronomical Society of Australia},
  year    = {2025},
  eprint  = {2502.19555}
}

@article{pruzhinskaya2023supernova,
  author  = {Pruzhinskaya, M. V. and Ishida, E. E. O. and others},
  title   = {Supernova search with active learning in {ZTF DR3}},
  journal = {Astronomy \& Astrophysics},
  volume  = {672},
  pages   = {A111},
  year    = {2023},
  eprint  = {2208.09053}
}

@article{houlsby2011bald,
  author  = {Houlsby, Neil and Husz{\'a}r, Ferenc and Ghahramani, Zoubin and Lengyel, M{\'a}t{\'e}},
  title   = {Bayesian Active Learning for Classification and Preference Learning},
  journal = {arXiv preprint arXiv:1112.5745},
  year    = {2011}
}

@article{nuggehalli2023direct,
  author  = {Nuggehalli, Shyam and Zhang, Jifan and Jain, Lalit and Nowak, Robert},
  title   = {{DIRECT}: Deep Active Learning under Imbalance and Label Noise},
  journal = {arXiv preprint arXiv:2312.09196},
  year    = {2023}
}

@article{rehemtulla2024btsbot,
  author = {Rehemtulla, Nabeel and Miller, Adam A. and Jegou Du Laz, Theophile
            and others},
  title = {{The Zwicky Transient Facility Bright Transient Survey. III.
            BTSbot: Automated identification and follow-up of bright
            transients with deep learning}},
  journal = {The Astrophysical Journal},
  volume = {972},
  pages = {7},
  year = {2024},
  doi = {10.3847/1538-4357/ad5666}
}

@article{sravan2020refitt,
  author  = {Sravan, Niharika and Milisavljevic, Dan and others},
  title   = {Real-time Value-driven Data Augmentation in the Era of {LSST}},
  journal = {The Astrophysical Journal},
  volume  = {893},
  number  = {2},
  pages   = {127},
  year    = {2020},
  eprint  = {2003.08943}
}

@inproceedings{sravan2022autonomous,
  author    = {Sravan, Niharika and Graham, Matthew J. and Fremling, Christoffer and Coughlin, Michael W.},
  title     = {Autonomous Real-Time Science-Driven Follow-up of Survey Transients},
  booktitle = {Big Data Analytics (BDA 2021)},
  series    = {Lecture Notes in Computer Science},
  volume    = {13167},
  publisher = {Springer},
  year      = {2022}
}

@article{sravan2024machine,
  author  = {Sravan, Niharika and Graham, Matthew J. and Coughlin, Michael W. and Ahumada, Tomas and Anand, Shreya},
  title   = {Machine-directed Gravitational-wave Counterpart Discovery},
  journal = {The Astrophysical Journal},
  volume  = {974},
  number  = {2},
  pages   = {214},
  year    = {2024},
  doi     = {10.3847/1538-4357/ad7257},
  eprint  = {2307.09213}
}

@article{mahabal2019ml,
  author  = {Mahabal, Ashish and Rebbapragada, Umaa and Walters, Richard and others},
  title   = {Machine Learning for the {Zwicky Transient Facility}},
  journal = {Publications of the Astronomical Society of the Pacific},
  volume  = {131},
  pages   = {038002},
  year    = {2019},
  doi     = {10.1088/1538-3873/aaf3fa},
  eprint  = {1902.01936}
}

@ARTICLE{Blagorodnova2018,
   author = {{Blagorodnova}, N. and {Neill}, J.~D. and {Walters}, R. and {Kulkarni}, S.~R. and {Fremling}, C. and {Ben-Ami}, S. and {Dekany}, R.~G. and {Fucik}, J.~R. and {Konidaris}, N. and {Nash}, R. and {Ngeow}, C.-C. and {Ofek}, E.~O. and {O'Sullivan}, D. and {Quimby}, R. and {Ritter}, A. and {Vyhmeister}, K.~E.},
    title = "{The SED Machine: A Robotic Spectrograph for Fast Transient Classification}",
  journal = {PASP},
     year = 2018,
   volume = {130},
   number = {985},
    pages = {035003},
      doi = {10.1088/1538-3873/aaa53f}
}

@ARTICLE{Rigault2019,
   author = {{Rigault}, M. and {Neill}, J.~D. and {Blagorodnova}, N. and {Dugas}, A. and {Feeney}, M. and {Walters}, R. and {Brinnel}, V. and {Copin}, Y. and {Fremling}, C. and {Nordin}, J. and {Sollerman}, J.},
    title = "{Fully automated integral field spectrograph pipeline for the SEDMachine: pysedm}",
  journal = {A\&A},
     year = 2019,
   volume = {627},
    pages = {A115},
      doi = {10.1051/0004-6361/201935344}
}

@ARTICLE{Kim2022,
   author = {{Kim}, Y.-L. and {Rigault}, M. and {Neill}, J.~D. and {Briday}, M. and {Copin}, Y. and {Lezmy}, J. and {Dhawan}, S. and {Dugas}, A. and {Fremling}, C. and {Kulkarni}, S.~R. and {Walters}, R. and {Nordin}, J. and {Sollerman}, J.},
    title = "{New Modules for the SEDMachine to Remove Contaminations from Cosmic Rays and Non-target Light: byecr and contsep}",
  journal = {PASP},
     year = 2022,
   volume = {134},
   number = {1032},
    pages = {024505},
      doi = {10.1088/1538-3873/ac50a0}
}

\end{document}